\documentclass{VRIH2026}
\usepackage{fancyvrb}
\usepackage{algorithm}
\usepackage{array}
\usepackage{enumitem}
\usepackage{float}
\usepackage{microtype}
\DefineVerbatimEnvironment{verbatim}{Verbatim}{fontsize=\footnotesize}
\providecommand{\tightlist}{\setlength{\itemsep}{0pt}\setlength{\parskip}{0pt}}
\setlist[enumerate]{leftmargin=*,itemsep=3pt}
\hypersetup{pdftitle={Spatial learning for visually impaired students based on rapid 3D reconstruction},pdfauthor={Shiqi Huang; Chenhe Fan; Zihan Wang; Bojian Li; Yachun Fan; Jianwei Guo}}
\makeatletter
\renewcommand\title[2]{\def\@title{#1}\def\@titlecitation{#2}}
\renewcommand\maketitle{
  \begin{center}
  {\fontsize{16}{20}\selectfont\bfseries\@title\par}\vspace{4mm}
  {\normalsize Shiqi HUANG\textsuperscript{1}, Chenhe FAN\textsuperscript{2}, Zihan WANG\textsuperscript{3}, Bojian LI\textsuperscript{1},
  Yachun FAN\textsuperscript{1*}, Jianwei GUO\textsuperscript{1}\par}\vspace{3mm}
  {\footnotesize\textsuperscript{1}School of Artificial Intelligence, Beijing Normal University, Beijing, China\\
  \textsuperscript{2}School of Computer Science and Technology, Xi'an University of Posts and Telecommunications, Xi'an, China\\
  \textsuperscript{3}School of Computing, National University of Singapore, Singapore\par}
  {\footnotesize *Corresponding author: \href{mailto:fanyachun@bnu.edu.cn}{fanyachun@bnu.edu.cn}\par}
  \end{center}\vspace{2mm}
  {\small\noindent\textbf{Abstract}\quad\@abstract\par}\vspace{2mm}
  {\small\noindent\textbf{Keywords}\quad\@keywords\par}\vspace{4mm}
}
\makeatother
\begin{document}
\pagestyle{plain}
\raggedbottom
\title{Spatial learning for visually impaired students based on rapid 3D reconstruction}{Spatial learning for visually impaired students based on rapid 3D reconstruction}

\abstract{
Pre-visit spatial learning helps visually impaired students understand unfamiliar educational environments and prepare for independent mobility. However, creating accessible learning materials requires substantial manual effort. We address the task of generating auditory spatial learning materials from a single monocular indoor video. The goal is to reconstruct navigable space, identify feasible routes, and translate them into structured auditory instructions describing movement sequences, spatial relationships, and recognizable landmarks for pre-visit rehearsal.
This requires efficient reconstruction of navigable geometry and reliable grounding of language in spatial information. We propose a framework that combines feed-forward 3D reconstruction, automatic route planning, generative panoramic rendering, and geometry-constrained instruction generation. The reconstructed scene provides traversable regions for A*-based route planning, while path smoothing and turn analysis determine key waypoints for RGB-D panoramic rendering. At these waypoints, Qwen3-VL extracts candidate environmental cues, which are incorporated into a geometry-derived action sequence through rule-based composition and consistency checks. This design separates geometric navigation constraints from semantic descriptions, ensuring that generated instructions remain aligned with the route.
Experiments across three indoor environments and 600 routes demonstrate the feasibility of the workflow, with 88.33\% of routes classified as fully correct and sufficiently supported under model-based verification. A preliminary study involving 12 blindfolded sighted adults suggests improvements in turn-order recall and perceived instruction memorability. These findings support the potential of video-based auditory materials for pre-visit spatial learning, although their effectiveness for visually impaired students requires further evaluation. The data used in this study are publicly available at \url{https://github.com/shiqi1717123/video-to-spatial-learning}.
}

\maketitle

\begin{figure}[!htbp]
\centering
\includegraphics[width=\linewidth,height=0.58\textheight,keepaspectratio]{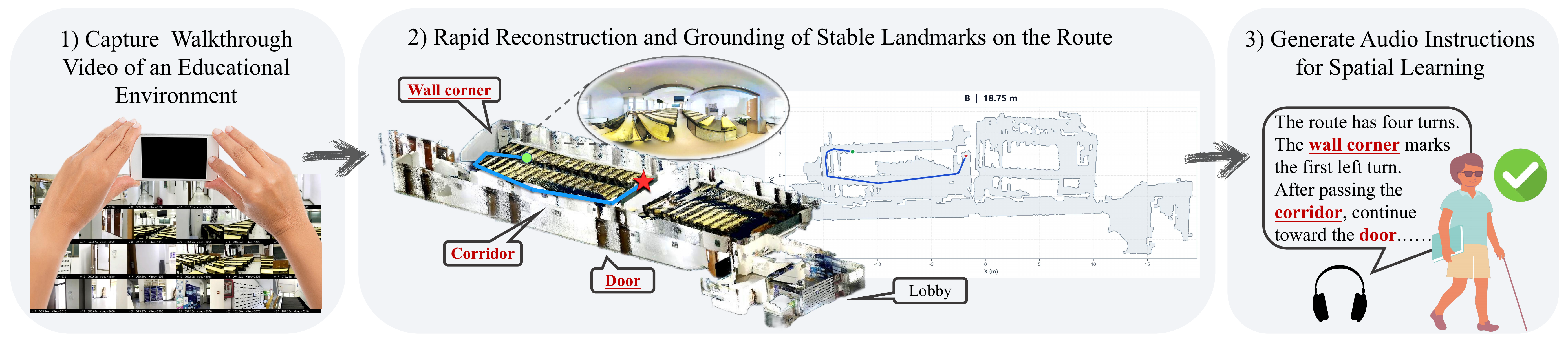}
\caption{\textbf{From a walkthrough video to natural-language-guided spatial learning.} The proposed framework transforms one single smartphone video of an educational environment into route-based natural-language audio instructions for students with visual impairments. By describing routes, stable landmarks, and their spatial relationships, these instructions support familiarization with the environment for pre-visit learning.}
\end{figure}

\section{Introduction}\label{introduction}

For visually impaired students, spatial learning and independent mobility in complex educational environments often rely on Orientation and Mobility (O\&M) training. Through verbal descriptions, on-site guidance, white-cane practice, and recognition of auditory and tactile landmarks, specialists help students understand environmental layouts, establish directional relationships, and learn routes \cite{r1,r2}. However, this training requires specialists to accompany and assist students with visual impairments as they repeatedly practise travelling along fixed routes. It therefore depends heavily on specialist availability. This means that students have fewer opportunities to practise. 
Our study therefore explores affordable ways to facilitate spatial learning in educational spaces by providing automated support for pre-visit familiarization and independent O\&M practice. Existing automated guidance systems organize localization results, route information, and environmental cues into stepwise navigation instructions using digital maps or spatial anchors \cite{r4,r5,r6}. In educational settings, guidance should also help students understand landmarks, turns, and connections between functional areas. Supporting these learning objectives requires closer integration of environmental modeling, route organization, and language generation.

Several challenges remain when adapting existing guidance systems to complex educational environments. First, approaches that require prebuilt maps involve site-specific data acquisition and map creation, as well as ongoing maintenance. Second, when scene representations are not directly integrated with route generation, identifying traversable areas and planning routes may require additional processing steps. This can make it harder to automate the workflow from scene capture to guidance generation. Third, rendering novel views from sparse point clouds can produce holes and reveal regions not captured in the source data. Generative completion can improve visual completeness, but it does not guarantee that the synthesized content matches the physical environment \cite{r7}. Fourth, although multimodal models can generate detailed environmental descriptions, image-based instruction generation may misidentify landmarks or produce descriptions that are not grounded in the visual evidence \cite{r6,r8,r9}. Finally, when instructions are not explicitly grounded in waypoint positions, orientations, and spatial relationships between successive waypoints, descriptions of distances, turns, and landmark relationships may be inconsistent along the route.

Motivated by these challenges, we propose a scene-based guidance framework that integrates 3D reconstruction, automatic route planning, panoramic rendering, and natural-language instruction generation into a single workflow for spatial learning (Figure 1). Starting from a single monocular indoor video, a feed-forward neural network estimates depth and camera poses for overlapping video chunks. The resulting local reconstructions are aligned and fused into a unified point-cloud scene, which provides a common spatial reference for subsequent stages. Traversable regions are extracted from this scene to define the search space for A*, which computes a route between user-selected endpoints. The route is then sampled and analyzed for turns to determine key waypoint positions and viewing orientations. These waypoint poses specify the locations and orientations for panoramic rendering, while point-cloud projection and generative RGB-D completion produce the corresponding panoramic observations. The observations and route geometry then provide inputs for natural-language instruction generation. A vision--language model receives task prompts, panoramas, and read-only route geometry to extract candidate spatial cues. A rule-based module combines these cues with a geometry-derived action skeleton to form stepwise instructions, followed by consistency checks. The framework reduces manual scene preparation and guidance authoring while supporting pre-visit familiarization, route rehearsal, and learning of spatial relationships. Its contributions are threefold:

\begin{enumerate}
\def\labelenumi{\arabic{enumi}.}
\tightlist
\item
  \textbf{A rapid-reconstruction framework for spatial learning in educational environments. }Starting from a single video of a classroom, laboratory, library, or teaching building, the framework connects point-cloud reconstruction, route planning, panoramic rendering at key poses, and instruction generation in a reusable workflow.
\item
  \textbf{Automatic trajectory generation constrained by traversable space. }Traversability is computed from the reconstructed point cloud, routes are planned between selected endpoints, and route geometry determines distances, turns, and keypoints. Sampling and turn analysis then guide panoramic rendering at the resulting poses.
\item
  \textbf{Geometry-constrained spatial instruction generation.} A vision--language model extracts relevant environmental cues from panoramas and task prompts, and a rule-based module organizes them into concise, stepwise instructions intended to reduce ambiguity and support recall.
\end{enumerate}

\section{Related work}\label{related-work}

\subsection{Spatial learning for visually impaired students}

Spatial learning in unfamiliar environments involves acquiring landmark, route, and survey knowledge, which represent complementary aspects of spatial understanding \cite{r3}. For people who are blind or have low vision, auditory, haptic, and multimodal cues can support the formation of spatial representations without relying on visual access \cite{r1}. Prior studies have demonstrated the potential of virtual environments for learning real-world spatial layouts before physical visits. Connors et al.~\cite{r32} used an audio-based environment simulator (AbES) to support learning of an unfamiliar building and investigated the transfer of acquired knowledge to real-world navigation. Lahav \cite{r33} compared virtual exploration interfaces and their effects on cognitive-map formation and real-space orientation. Picinali et al.~\cite{r34} investigated auditory virtual reality for acquiring spatial knowledge of architectural environments.

Other studies have improved nonvisual interaction within virtual environments. Siu et al.~\cite{r10} developed a virtual white cane providing haptic and auditory feedback, while Ribeiro et al.~\cite{r11} investigated locomotion techniques for blind users in virtual reality. RAVEN \cite{r12} enables blind and low-vision users to query and modify virtual scenes through natural-language interaction. In physical environments, PathFinder \cite{r5} and WanderGuide \cite{r6} explore map-less robotic assistance for indoor navigation and exploration. Abraham and Namboodiri \cite{r13} further discuss exploration-oriented wayfinding design to support spatial learning.

These studies establish the value of nonvisual spatial exploration and pre-visit learning, while highlighting different approaches to accessible interaction and on-site guidance. However, preparing learning representations for newly encountered physical environments can still require substantial environment-specific effort. 

\subsection{Rapid 3D reconstruction}

Efficient scene reconstruction is important for converting ordinary video observations into spatial representations suitable for navigation and learning. Conventional structure-from-motion and multiview stereo pipelines, such as COLMAP \cite{r14,r15}, recover scene geometry through image correspondence, camera-pose estimation, and multiview optimization. Although these approaches provide established geometric reconstruction procedures, their multiple processing stages can increase scene-preparation effort.

Recent feed-forward methods use learned geometric priors to predict scene structure more directly. DUSt3R \cite{r16} estimates 3D point maps from image pairs, and MASt3R \cite{r17} enhances geometric matching through learned features and 3D constraints. VGGT \cite{r18} jointly predicts camera parameters, depth, and geometric representations, while MASt3R-SLAM and SLAM3R \cite{r19,r20} extend learned geometric reconstruction to sequential monocular observations. Depth Anything 3 \cite{r22}, together with DA3-Streaming \cite{r23}, further supports long-sequence processing through chunkwise inference, registration, and fusion.

However, reconstructed geometry does not directly specify traversable regions, obstacle clearance, route connectivity, or viewpoints relevant to spatial learning. These properties must be derived from the scene representation before learning trajectories can be organized. In addition, sparse or incomplete geometry can limit the visual context available at viewpoints along a planned route. SE3DS \cite{r7} addresses novel-view synthesis by completing RGB-D images from incomplete point-cloud reprojections. Although generative completion improves visual coverage, synthesized regions may contain details that are not directly supported by observations of the physical environment.

Building on these methods, our framework uses feed-forward reconstruction to obtain scene geometry, extracts connected traversable regions for route planning, and generates panoramic observations at selected route keypoints. The emphasis is on connecting reconstructed spatial information to the subsequent organization of auditory learning materials.

\subsection{Visually grounded instruction generation}

Language-based accessibility systems translate visual information into descriptions that users can access through nonvisual modalities. WorldScribe \cite{r24} provides context-aware live visual descriptions adapted to user intent and environmental conditions, while CustomAD \cite{r25} supports personalized audio descriptions for video accessibility. These systems demonstrate the importance of relevant and accessible descriptions, but their primary objectives differ from organizing geometrically consistent instructions across a predefined indoor route.

Research on vision-and-language navigation (VLN) has also advanced the integration of visual observations, language, and spatial reasoning. R2R and VLN-CE \cite{r26,r27} establish benchmarks for following navigation instructions in discrete and continuous environments. NavGPT, MapGPT, and NavGPT-2 \cite{r28,r29,r30} further explore language-model-based navigation reasoning and map-informed decision-making. In contrast to instruction following, navigation instruction generation aims to produce language descriptions from trajectories and environmental observations. C-Instructor \cite{r35} incorporates landmark reasoning and spatial topology to improve the controllability of generated instructions. MAPInstructor \cite{r9} introduces voxel-based scene representations, topological map context, and landmark uncertainty assessment to improve instruction coherence and reduce unsupported landmark predictions.

These studies demonstrate the benefits of spatial representations and semantic reasoning for navigation language generation. However, generating auditory materials for pre-visit spatial learning additionally requires motion facts to remain consistent with planned routes and environmental cues to be associated with specific observation points. Our approach separates these responsibilities: route geometry determines an immutable sequence of actions, a vision--language model extracts candidate landmarks from route-indexed panoramas, and rule-based composition and consistency checks organize the resulting instructions. This design constrains navigation actions independently of language generation and links semantic cues to available visual observations, while recognizing the limitations of evidence derived from generatively completed views.

\section{Method}\label{method}
Our framework transforms a monocular indoor walkthrough video into spatial learning materials through three stages: scene reconstruction and traversability estimation, route planning and panoramic rendering, and natural-language instruction generation (Figure 2). In the first stage, a feed-forward network predicts depth and camera poses, which are used to reconstruct a point-cloud scene. Traversable regions are then estimated from this scene to define the search space for route planning. In the second stage, start and goal points are selected subject to distance constraints, and A* search computes a route through the traversable regions. Route sampling and turn analysis determine key waypoint positions and viewing orientations. These poses guide generative panoramic rendering, producing observations for subsequent spatial cue extraction. In the third stage, route geometry defines a fixed action skeleton containing distances between successive waypoints, turn directions, the action sequence, and stopping positions. This skeleton remains unchanged during instruction generation. A vision–language model extracts candidate spatial cues from the panoramic observations, and a rule-based module combines selected cues with the skeleton. The resulting instructions undergo consistency checks covering action descriptions, landmark order, and spatial relationships. Instructions that pass these checks are linked to the corresponding waypoints and converted into audio learning materials. Throughout this stage, route geometry constrains the action content, while panoramic observations provide visual evidence for spatial descriptions.

\begin{figure}[!htbp]
\centering
\includegraphics[width=\linewidth,height=0.58\textheight,keepaspectratio]{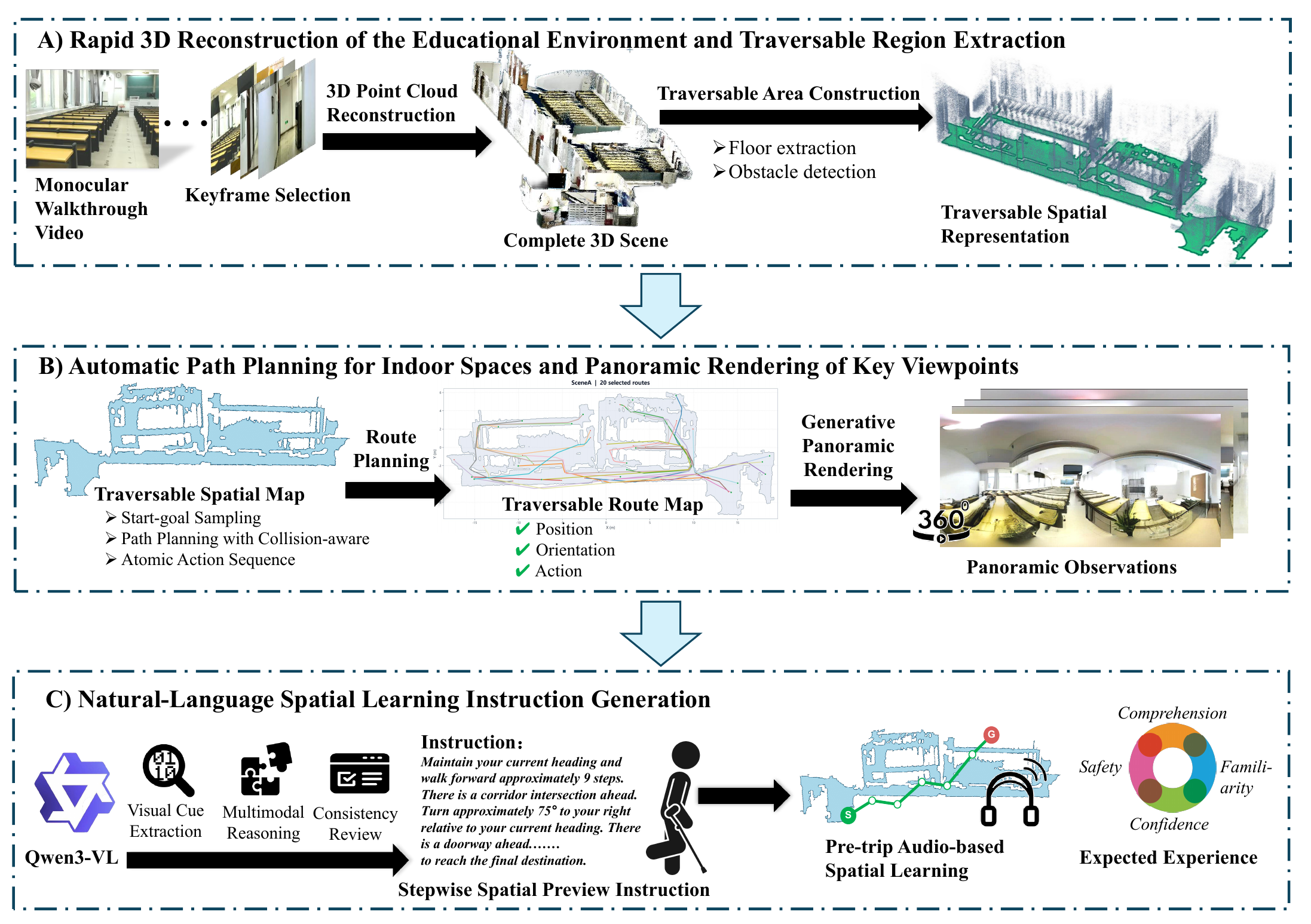}
\caption{\textbf{Processing pipeline of the proposed framework.} (A) A monocular indoor video is reconstructed into a colored point cloud, from which traversable regions are extracted. (B) Routes are planned within these regions, and panoramic observations are generated at key waypoints. (C) A vision--language model extracts spatial cues, which are combined with geometry-derived actions through rule-based composition and consistency checks to produce auditory instructions for pre-visit route learning.}
\end{figure}

\subsection{3D scene representation}\label{d-scene-representation}

We recover local geometry from video observations using feed-forward inference with DA3-Streaming \cite{r22,r23}. Inter-chunk registration and loop-closure optimization maintain consistency over long sequences. To derive traversable space, the fused point cloud is denoised, a floor plane is estimated, and the coordinate frame is aligned with its normal. Floor support and obstacles are projected onto a 2D grid, followed by obstacle dilation and connectivity analysis.

\subsubsection{Rapid scene reconstruction}\label{rapid-scene-reconstruction}

A pretrained feed-forward network directly estimates depth and camera parameters for input frames. Registration and fusion of overlapping chunks then produce the reconstructed scene. Thus, rapid reconstruction refers to feed-forward geometric estimation combined with subsequent alignment and fusion.

Frame sampling and keyframe selection reduce redundant observations while retaining views of doorways, corridor junctions, and major turns. To control memory consumption and accumulated pose drift, the sequence is divided into chunks of \(L\) frames with an overlap of \(O\) frames; we use \(L=48\) and \(O=24\). For each frame, the model predicts a depth map \(D_i\), camera intrinsics \(K_i\), and world-to-camera extrinsics \([R_i\mid t_i]\). Back-projection recovers 3D points and their original image colors:

\begin{equation}
\begin{aligned}
p_i(u,v)&=R_i^{\mathsf T}\left[D_i(u,v)K_i^{-1}\mathbf{u}-t_i\right],\\
c_i(u,v)&=I_i(u,v).
\end{aligned}
\end{equation}

Here, \(\mathbf{u}=[u,v,1]^{\mathsf T}\) is the homogeneous pixel coordinate, and \(p_i\) and \(c_i\) denote the point position and RGB color, respectively.

Overlapping frames provide 3D correspondences for aligning reconstructed chunks. Confidence-weighted robust similarity registration estimates scale, rotation, and translation:

\begin{equation}
\underset{s,R,t}{\operatorname{argmin}}\;\sum_{j\in\Omega_k} w_j\rho_\delta\!\left(\left\|q_j-(sRp_j+t)\right\|_2\right).
\end{equation}

Here, \(\Omega_k\) is the set of valid correspondences, \(w_j=\sqrt{c_j^{k-1}c_j^k}\) is the joint confidence weight, \(\rho_\delta\) is the Huber loss, and \(s>0\), \(R\in SO(3)\). Adjacent chunks are registered sequentially; visual loop closures in revisited regions and global \(\operatorname{Sim}(3)\) optimization reduce accumulated drift.

Local registration and global fusion yield a dense colored point cloud covering the observed regions. The geometry is directly associated with the original image colors, without additional surface meshing or texture mapping. This simplifies scene construction and provides a shared representation of geometry and appearance for traversability analysis and egocentric rendering.

\subsubsection{Traversable-region estimation}\label{traversable-region-estimation}

The fused point cloud may contain errors from depth prediction, registration, and occlusion boundaries. We first filter points with low predicted confidence and apply statistical outlier removal to suppress isolated or locally inconsistent points. RANSAC estimates the floor plane \(n^{\mathsf T}p+b=0\), and its normal defines the vertical axis of a floor-aligned coordinate system with \(z=0\) at the floor. Point heights identify floor and obstacle regions, which are projected onto a 2D grid. Local gaps in floor observations are filled only when surrounding floor support is continuous and no obstacle evidence is present. The traversable region is

\begin{equation}
\mathcal{N}=\operatorname{CC}_{\max}\!\left(\mathcal{F}-\mathcal{O}_s\right),
\end{equation}

where \(\mathcal{F}\) contains observed and locally completed floor cells, \(\mathcal{O}_s\) denotes obstacles dilated by a clearance radius \(r\), and \(\operatorname{CC}_{\max}\) retains the largest connected component. Obstacle dilation excludes narrow gaps, while connectivity filtering removes disconnected regions and reduces unsupported apparent passages.

\subsection{Trajectory generation for spatial learning}\label{trajectory-generation-for-spatial-learning}

To support learning about different routes and environments, we automatically construct trajectories containing both path geometry and panoramic observations. Start and goal locations are selected within traversable space subject to distance constraints. A clearance-aware A* variant searches the 2D grid, balancing route length and obstacle clearance. B-spline fitting reduces abrupt heading changes caused by grid discretization. Arc-length sampling and turn analysis determine keypoint positions and orientations, which guide panoramic rendering in the reconstructed scene. The resulting observations are ordered along the route.

\subsubsection{Geometric route search}\label{geometric-route-search}

We construct a graph \(G=(V,\mathcal{E})\) over traversable space. Nodes represent traversable cell centers, and edges connect neighboring cells when the connections pass collision checks. Start and goal nodes \(u\) and \(v\) satisfy

\[d_s\leq\|x_u-x_v\|_2\leq d_b,\]

where \(x_u\) and \(x_v\) are their coordinates, and \(d_s\) and \(d_b\) are lower and upper distance limits selected according to scene size.

A clearance-penalized A* variant uses the following edge cost and node evaluation function:

\begin{equation}
\begin{aligned}
c(u,v)&=\|x_v-x_u\|_2+\frac{\lambda}{\max(D(v),\varepsilon)},\\
f(v)&=g(v)+\|x_v-x_{\mathrm{goal}}\|_2+\frac{\lambda}{\max(D(v),\varepsilon)}.
\end{aligned}
\end{equation}

Here, \(D(v)\) is the Euclidean distance to the nearest obstacle, \(\lambda\) weights clearance, \(\varepsilon>0\) prevents division by zero, and \(g(v)\) is the accumulated path cost. The route undergoes line-of-sight pruning, smoothing, and segmentwise collision checks, yielding waypoints \(q_j\). Travel distances and turn angles are calculated as

\begin{equation}
\begin{aligned}
l_j&=\|q_{j+1}-q_j\|_2,\\
\Delta\theta_j&=\operatorname{wrap}(\theta_j-\theta_{j-1}),
\end{aligned}
\end{equation}

where \(\theta_j=\operatorname{atan2}(y_{j+1}-y_j,x_{j+1}-x_j)\). Forward movement, left turns, right turns, and stopping are extracted as atomic actions, and consecutive compatible actions are merged. The resulting representation records keypoint positions, headings, and action constraints.

Grid-based routes often contain staircase-like segments that would otherwise cause frequent, unnecessary heading changes during viewpoint sampling. We remove duplicate nodes, merge collinear segments, and fit a cubic B-spline to the ordered points. The smoothed path is then checked for collisions.

\subsubsection{Panoramic rendering}\label{panoramic-rendering}

Key waypoints are selected at the start and destination, at major turns, and where the spatial structure changes. Their positions and viewing orientations determine the panoramic observations used to describe the surrounding environment.

RGB-D panorama is generated at each selected waypoint using a SE3DS-based rendering procedure \cite{r7} that combines geometric reprojection with generative completion. For each waypoint, we define a target camera frame using its position and travel heading, with the heading corresponding to zero horizontal azimuth. The colored scene point cloud is transformed into this frame and projected onto an equirectangular image using spherical projection. Depth-based visibility handling resolves overlapping projections to produce an initial RGB-D panorama.
Limited scene coverage, sparse point sampling, and occlusions leave missing regions in this initial panorama. Conditioned on the incomplete reprojection, an image-to-image generative adversarial network jointly predicts color and depth to produce a completed target-view panorama. The reprojection provides geometric evidence for observed regions, while learned indoor-scene priors synthesize plausible content where observations are unavailable.
Each generated panorama is then indexed by its waypoint position, travel heading, cumulative distance along the route, and route order. Together, these indexed panoramas form an observation sequence for subsequent spatial cue extraction and instruction generation.

\subsection{Natural-language instruction generation}\label{natural-language-instruction-generation}

We use the vision--language model \texttt{Qwen3-VL-Plus} \cite{r31} to extract spatial cues from a trajectory comprising a geometric route and rendered panoramas at sampled nodes. The model outputs candidate cues; a rule-based module combines them with the geometry-derived action skeleton to produce navigation instructions.

The action skeleton fixes forward distances, turn directions, action order, and stopping positions and cannot be modified by the model. The model extracts candidate cues such as doorways, corridors, wall corners, and fixed fixtures from the corresponding panoramas. These cues are filtered by visibility, stability, and action relevance before being combined with geometric actions.

Instructions use concise, stepwise language for auditory presentation. Each sentence contains one principal action and, when supported by visible evidence, a relevant landmark. Travel distances are expressed as step counts, and turns specify a left or right direction and an approximate angle. Colors, decorations, and movable objects are avoided as primary references.

The system checks consistency with the action skeleton, landmark order, and relative spatial relationships. It also verifies whether each cue is supported by the corresponding panorama. Descriptions with action conflicts, incorrect relationships, or unsupported landmarks are regenerated or removed. These checks constrain instruction content to the planned route and available scene evidence.

Accepted instructions are converted into audio for the complete route using consistent speech-synthesis settings and remain associated with route keypoints. The reconstructed space supports route planning, egocentric rendering, and instruction verification. Students can only access the resulting position, direction, landmark, and connectivity information through audio.

Table 1 presents translated excerpts from the implemented prompt. The model returns structured spatial cues, and the rule-based module composes the final instructions.

\begin{table}[!htbp]
\centering
\caption{\textbf{Core requirements in the spatial-cue extraction prompt (translated excerpts)}}
\label{tab:1}
\footnotesize
\setlength{\tabcolsep}{4pt}
\renewcommand{\arraystretch}{1.15}
\begin{tabularx}{\linewidth}{>{\raggedright\arraybackslash}p{0.17\linewidth} >{\raggedright\arraybackslash}X}
\toprule
\textbf{Item} & \textbf{Prompt requirement} \\
\midrule
Task & ``Extract stable spatial cues from route-ordered panoramas to help users understand, remember, and recognize key nodes. Do not generate complete navigation instructions. "\\
Input & ``Read-only route geometry: node\_id, action type, distance, turn direction and angle, and stopping position; corresponding equirectangular evidence frames for each node\_id." \\
Geometric constraints & ``Route geometry is the sole source of motion facts. Do not modify or infer actions, distances, turn directions or angles, action order, or stopping positions." \\
Evidence and filtering & ``Describe only directly visible content. Prefer fixed, large-scale structures. Retain at most one primary cue per node. Omit a cue if evidence is insufficient, direction is uncertain, or confidence is below 0.65." \\
Directional reference & ``Distinguish headings before an action, after an action, and at a stop. The horizontal center of the panorama faces forward; both image edges face backward." \\
Output & ``Return JSON only, including cues, route\_accessibility\_assessment, and route\_level\_notes. Cue fields include node\_id, cue\_role, cue\_timing, landmark, relative\_direction, direction\_reference, evidence, and confidence. "\\
\bottomrule
\end{tabularx}
\end{table}

The following example illustrates the output schema:

\begin{verbatim}
{"cues": [{"node_id": "node_002", "landmark": "corridor junction",
 "relative_direction": "ahead", "cue_role": "turn_trigger",
 "cue_timing": "before_action",
 "direction_reference": "heading_before_action",
 "evidence": "structural evidence", "confidence": 0.90}]}
\end{verbatim}

The implemented output retains the complete interface fields. Actions and distances are not regenerated from this JSON.

The learning materials follow the route and organize information at three complementary levels. Location cues identify key nodes through major regions and fixed landmarks. Spatial relationships describe left/right, front/back, adjacency, and connectivity. The route sequence connects forward movements, turns, and stops. Together, these levels help users understand how landmarks and regions connect along a route.

Before executing a real route, users listen to the complete audio to learn the landmark order, the number and direction of turns, and associations between landmarks and actions. Navigation audio is disabled during formal route execution, allowing us to assess whether the learned spatial representation supports route completion under supervision.

\section{Experiments}\label{experiments}

The evaluation addresses three aspects: scene preparation, including rapid reconstruction, point-cloud refinement, traversability extraction, and panoramic rendering; conversion of geometry and landmarks into auditory instructions; and the effects of the learning materials on nonvisual route understanding and execution.

\subsection{Rapid reconstruction and scene rendering}\label{rapid-reconstruction-and-scene-rendering}

We evaluate three indoor environments with different spatial structures. SceneA is an educational building containing classrooms, corridors, and a lobby. SceneB is a long, narrow corridor, and SceneC is a single-story dwelling with interconnected rooms. These environments cover an open composite layout, an elongated passage, and a multiroom topology.

A continuous monocular video recorded with an ordinary mobile device is the sole input. Overlapping-chunk reconstruction and global registration directly produce a dense colored point cloud. Associating geometry with source-image colors avoids additional triangular meshing and texture mapping while supporting spatial analysis and egocentric rendering.

For a typical indoor video lasting approximately 3 min, keyframe processing, reconstruction, dense point-cloud export, and scene preparation take approximately 10--30 min. Compared with the processing stages of conventional SfM--MVS pipelines such as COLMAP \cite{r14,r15}, the proposed workflow uses depth and camera prediction, chunk registration, and point-cloud fusion, reducing reliance on separate feature-matching and dense stereo stages. Omitting mesh construction and texture mapping further simplifies scene preparation.

The three scene reconstructions use 537, 285, and 279 frames and yield approximately 18.20, 16.47, and 17.51 million valid colored points, respectively. Major rooms, corridors, doorways, and connecting areas remain represented. Figure 3 shows the reconstructions, and Table 2 summarizes their scale and traversable-space statistics.

\begin{table}[!htbp]
\centering
\caption{\textbf{Reconstruction scale and traversable-space statistics}}
\label{tab:2}
\footnotesize
\setlength{\tabcolsep}{4pt}
\renewcommand{\arraystretch}{1.15}
\begin{tabularx}{\linewidth}{>{\raggedright\arraybackslash}p{0.23\linewidth} *{5}{>{\centering\arraybackslash}X}}
\toprule
\textbf{Scene} & \textbf{Frames} & \textbf{Valid points (million)} & \textbf{Traversable area (m$^2$)} & \textbf{Largest connected area (m$^2$)} & \textbf{Connected fraction} \\
\midrule
SceneA: \textbf{educational building} & 537 & 18.20 & 169.830 & 163.098 & 96.04\% \\
SceneB: \textbf{narrow corridor} & 285 & 16.47 & 80.135 & 79.480 & 99.18\% \\
SceneC: \textbf{multiroom dwelling} & 279 & 17.51 & 63.768 & 63.105 & 98.96\% \\
\bottomrule
\end{tabularx}
\end{table}

Raw point clouds exhibit coordinate-frame tilt, floating points, and missing floor observations. Floor-normal alignment establishes a common geometric reference for horizontal and vertical structures. Confidence filtering, statistical outlier removal, and constrained floor completion suppress low-quality points and floating noise, improving the clarity of building structures and object boundaries.

Floor and obstacle heights are projected onto a 2D grid. Missing floor cells are completed only where neighboring floor support is continuous and no obstacle evidence is present. Obstacle dilation and connectivity filtering reduce apparent passages caused by noise and incomplete observations while preserving major connections between rooms and corridors.

\begin{figure}[H]
\centering
\includegraphics[width=0.71\linewidth,height=0.58\textheight,keepaspectratio]{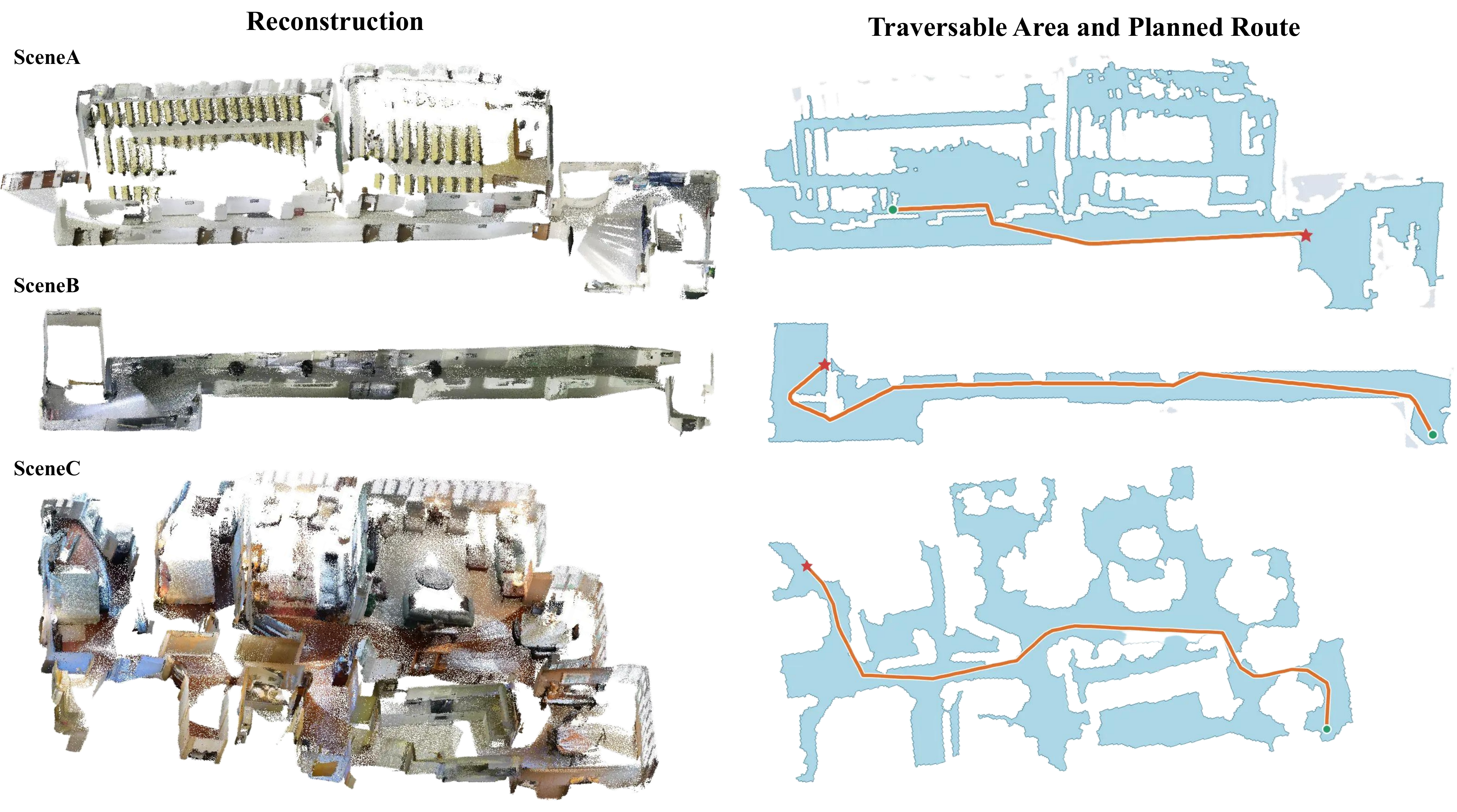}
\caption{\textbf{Three-dimensional reconstructions and traversable regions of the three experimental scenes.} Each colored point cloud is paired with a top-down traversability map, a representative route, and its start and goal locations.}
\end{figure}

The largest connected components account for 96.04\%, 99.18\%, and 98.96\% of the extracted traversable area in SceneA, SceneB, and SceneC, respectively (Table 2). Thus, the processing pipeline retains a connected principal region across the three layouts, providing a basis for route planning.

The reconstructed point cloud and planned route define virtual camera poses along each trajectory. Point-cloud projection supplies RGB-D guidance at these poses. When a virtual camera departs from the recording trajectory or exposes previously occluded areas, the projections contain holes. Generative adversarial completion predicts color and depth in these missing regions to produce panoramas with more complete visual coverage.

Combining geometric guidance with learned completion enables observations beyond the original camera viewpoints and reduces discontinuities caused by occlusion, viewpoint changes, and incomplete sampling. Doorways, corridor junctions, wall corners, and fixed fixtures can consequently be represented from successive traveler viewpoints along a planned route.

Figure 4 compares original video frames, point-cloud projections, and perspective views extracted from generated panoramas in four representative regions. The original frames are selected from nearby camera positions and orientations to allow qualitative comparison of spatial layout, structural details, and visual completion.

\begin{figure}[H]
\centering
\includegraphics[width=0.7\linewidth,height=0.58\textheight,keepaspectratio]{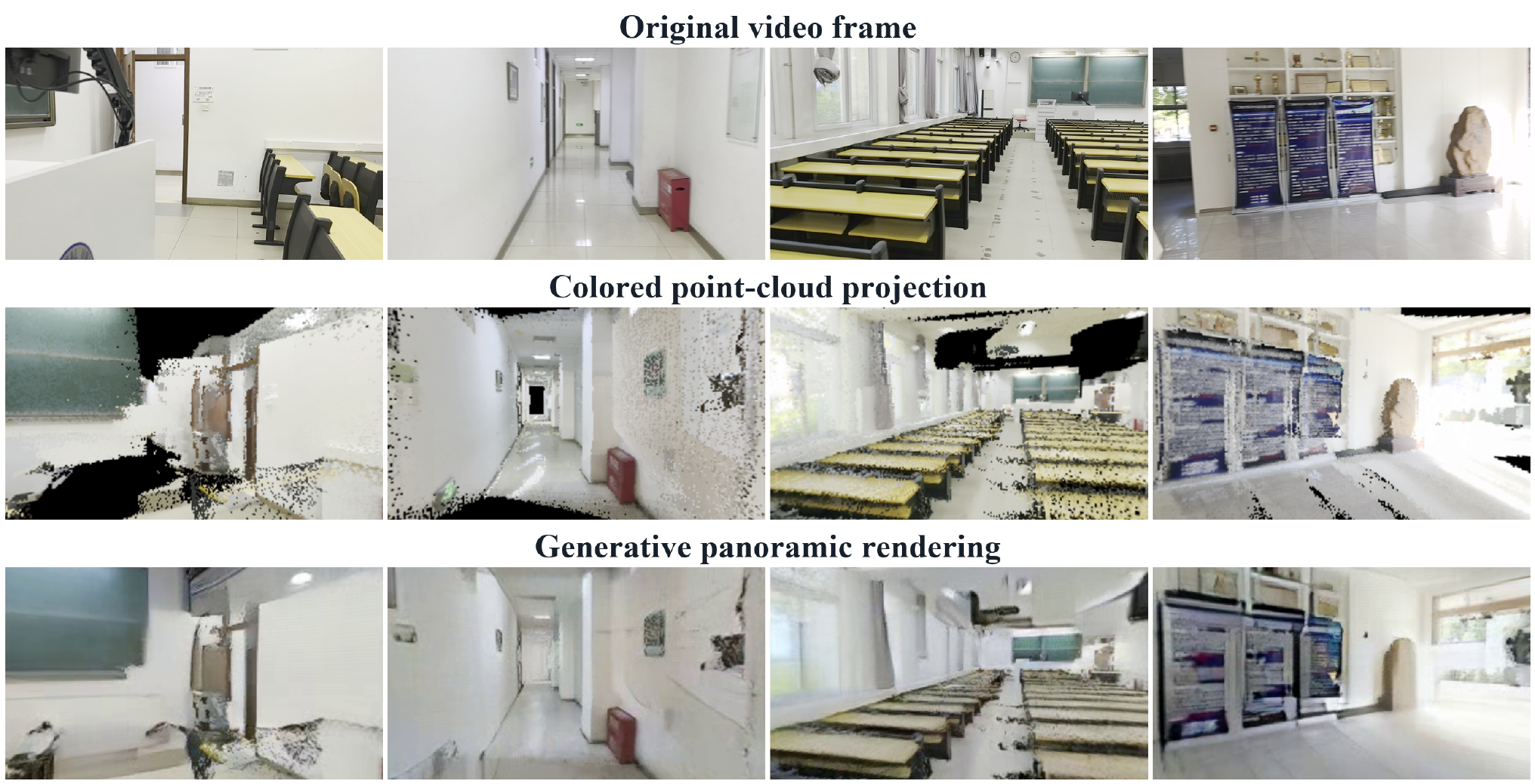}
\caption{\textbf{Qualitative comparison of original video frames, colored point-cloud projections, and perspective views extracted from generated panoramas.} The four regions comprise a classroom doorway, a corridor with side openings, a classroom with desk rows and a central aisle, and a lobby with distinctive landmarks. Original frames provide nearby-view references and are not pose-registered to the rendered views. Point-cloud projections and generated views share the same virtual camera poses and viewing parameters. Black regions indicate missing point-cloud coverage.}
\end{figure}

These results illustrate the conversion of ordinary monocular video into colored geometry, traversable space, and panoramic observations. Direct point-cloud reconstruction reduces additional modeling stages, geometric refinement supports spatial analysis, and generative rendering extends visual coverage at route viewpoints for subsequent cue extraction and auditory instruction generation.

\subsection{Instruction generation and error assessment}\label{instruction-generation-and-error-assessment}

We generate 200 routes in each reconstructed scene, yielding 600 test routes and their instructions. Route geometry first determines key nodes, headings, turn order, and connections between regions. Panoramas are rendered at these nodes, and the vision--language model extracts stable landmarks and scene semantics. Rule-based composition then combines the cues with geometric actions into auditory instructions.

Geometry specifies travel distances, turn directions, and action order; the reconstructed scene and panoramas supply evidence for landmarks and relative positions. Linking landmarks to specific route nodes constrains the language used to express spatial relationships and aims to reduce omitted actions, conflicting directions, and unsupported descriptions.

Figure 5 shows a representative SceneA route measuring 22.75 m with two major turns and five observation nodes. Cues include a corridor junction, doorways, and a fixed counter, associated with forward movement, turning, and stopping. The generated instructions describe a cumulative distance of 22.7 m, close to the planned route length.

\begin{figure}[!htbp]
\centering
\includegraphics[width=\linewidth,height=0.58\textheight,keepaspectratio]{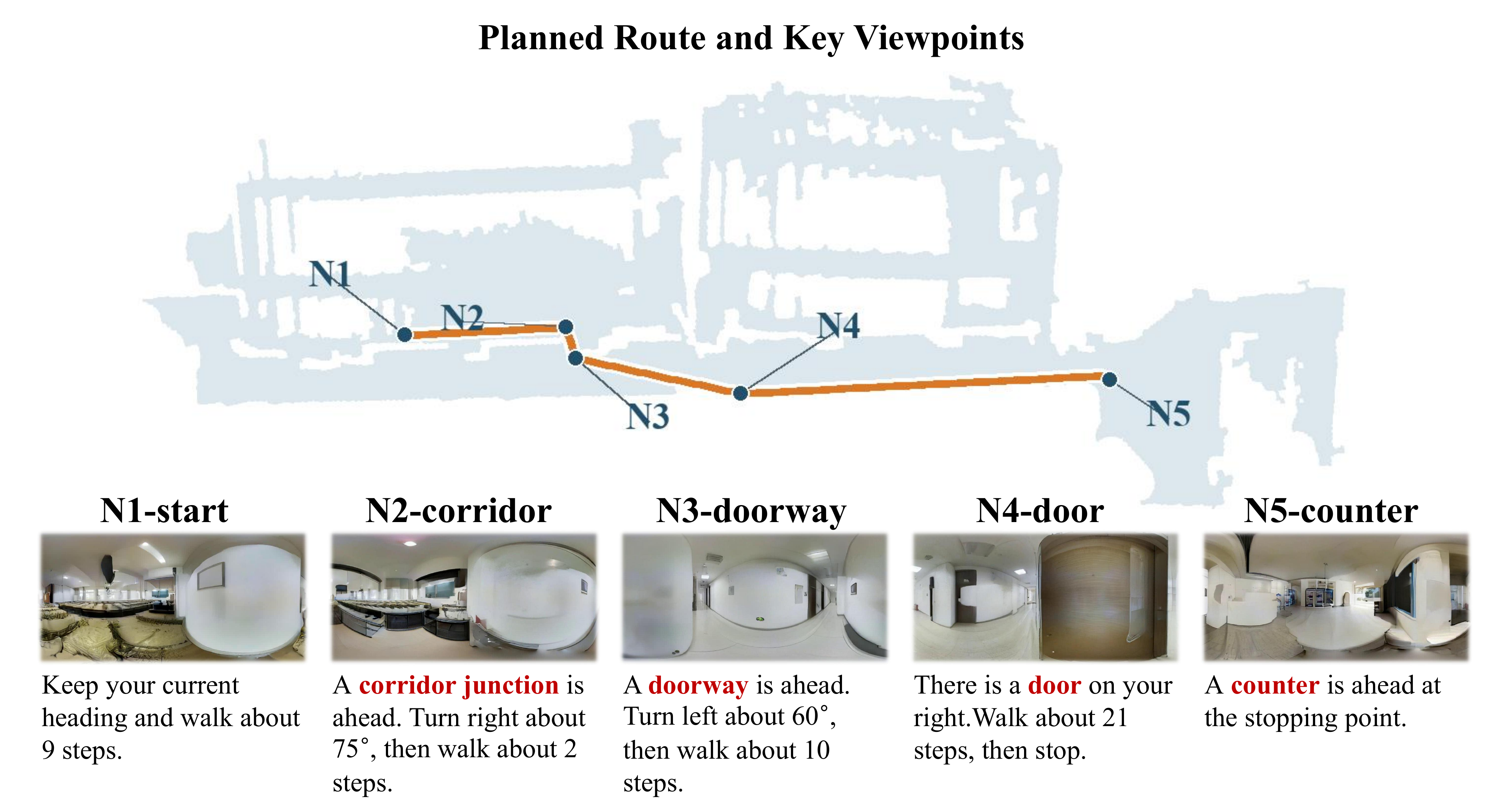}
\caption{\textbf{Example of spatial cue extraction and instruction generation.} The top-down map shows a 22.75 m route and five key viewpoints (N1--N5). Corresponding generated panoramic observations, extracted cues, and instructions are shown below. Red text highlights the extracted landmark cues incorporated into the instructions.}
\end{figure}

We assess instructions at the atomic-unit level using a separate model call and verification prompt under a common evaluation protocol. Three categories are considered: scene facts, spatial relationships, and navigation actions. Scene facts concern landmarks and objects; spatial relationships concern directions and relative positions; and actions concern distances, turns, order, and stopping. The category-specific error rate is

\begin{equation}
\operatorname{ER}_k=\frac{N_k^{\mathrm{err}}}{N_k},\qquad k\in\{\mathrm{fact},\mathrm{spatial},\mathrm{action}\},
\end{equation}

where \(N_k^{\mathrm{err}}\) and \(N_k\) are the numbers of erroneous and evaluated units in category \(k\), respectively. Descriptions that cannot be adequately supported by the available panoramas are labeled ``insufficient evidence.'' They remain in the denominator but are not counted as explicit errors. A route is considered fully correct only when every unit is correct and sufficiently supported.

Instruction generation, decomposition, and model-based verification across 600 routes yield 9,223 units. Of these, 9,082 (98.471\%) are classified as correct, 24 (0.260\%) as erroneous, and 117 (1.269\%) as having insufficient evidence. There is one explicit error among 2,161 scene-fact units (0.046\%), two among 2,161 spatial-relation units (0.093\%), and 21 among 4,901 action units (0.428\%). All category-specific error rates are below 0.5\%, with most residual errors involving action expression.

The overall unit-level error rates are 0.234\%, 0.428\%, and 0.189\% in SceneA, SceneB, and SceneC, respectively. Fully correct route rates are 90.50\%, 81.50\%, and 93.00\% (Table 3). Across all scenes, 530 of 600 routes are fully correct and sufficiently supported, corresponding to 88.33\% (Wilson 95\% confidence interval: 85.52\%--90.66\%).

\begin{table}[H]
\centering
\caption{Model-based instruction verification across three scenes}
\label{tab:3}
\footnotesize
\setlength{\tabcolsep}{4pt}
\renewcommand{\arraystretch}{1.15}
\begin{tabularx}{\linewidth}{>{\raggedright\arraybackslash}p{0.23\linewidth} *{5}{>{\centering\arraybackslash}X}}
\toprule
\textbf{Scene} & \textbf{Atomic units} & \textbf{Explicit errors} & \textbf{Insufficient evidence} & \textbf{Fully correct routes} & \textbf{Fully correct rate} \\
\midrule
SceneA & 3,419 & 8 & 26 & 181/200 & 90.50\% \\
SceneB & 2,103 & 9 & 61 & 163/200 & 81.50\% \\
SceneC & 3,701 & 7 & 30 & 186/200 & 93.00\% \\
Overall & 9,223 & 24 & 117 & 530/600 & 88.33\% \\
\bottomrule
\end{tabularx}
\par\smallskip\begin{minipage}{\linewidth}\footnotesize\textit{Note.} A fully correct route requires every unit to be correct and sufficiently supported. Units with insufficient evidence are not counted as explicit errors, but their routes are excluded from the fully correct category. Results are based on model-based unit-level verification.\end{minipage}
\end{table}

Twenty routes contain at least one explicit error, and 51 contain at least one unit with insufficient evidence; one route belongs to both groups. Thus, 70 routes fail the strict criterion for a fully correct route. Unlike unit-level error rates, this route-level measure jointly reflects the correctness and evidential support of successive instructions.

Of the 24 explicit errors, 11 concern distances or step counts (45.83\%), eight concern turns (33.33\%), two concern other spatial relationships, two concern stopping positions, and one concerns object identification. Distance and turn errors together account for 79.17\%, indicating that conversion from route geometry to action language remains the main source of explicit errors.

Overall, model-based verification indicates substantial consistency between reconstructed spatial information and generated instructions. The low rates for scene facts and spatial relationships suggest that scene representations provide useful evidence for organizing cues, while distance, step-count, and turn expressions remain priorities for improvement. 

\subsection{User study}\label{user-study}

We conducted a within-participant study comparing baseline navigation instructions with the proposed spatial-cue-enhanced instructions. Twelve sighted participants aged 18--23 completed learning and route-execution tasks while blindfolded, yielding 48 formal task records, 24 per condition. Participants learned the route from audio and then executed it without navigation audio under supervision. Appendix A.1--A.3 provides the design, task assignments, and scoring procedures.

Starting conditions, task rounds, and first versus repeated exposure to each physical route were counterbalanced. No within-condition comparison between first and repeated exposure reached statistical significance (all \(p\geq0.068\)), and between-condition comparisons of exposure-related changes were also nonsignificant (all \(p\geq0.094\)). Detailed results are provided in Appendix A.4.

Table 4 and figure 6 summarizes the main learning and execution outcomes.

\begin{figure}[!htbp]
\centering
\includegraphics[
    width=\linewidth,
    keepaspectratio
]{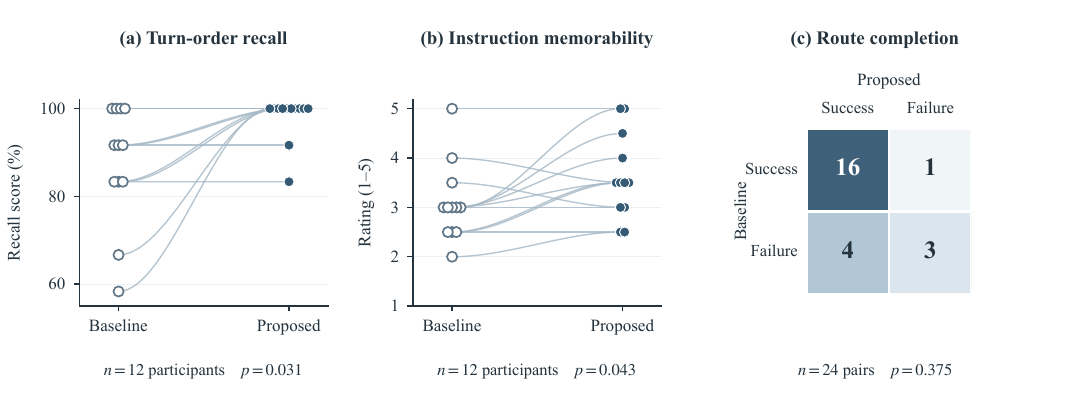}
\caption{\textbf{User-study outcomes under baseline and proposed instructions.}
(a) Turn-order recall and (b) perceived instruction memorability.
Each line connects one participant's scores under the two conditions.
Each score is the participant's mean across two routes.
(c) Route completion for 24 participant--route pairs.
Rows show baseline outcomes and columns show proposed outcomes.
Each cell gives the number of pairs with the corresponding combination of outcomes.
The reported $p$ values are from two-sided exact Wilcoxon signed-rank tests
in (a) and (b) and a two-sided exact McNemar test in (c).}
\label{fig:user-study-outcomes}
\end{figure}

\begin{table}[!htbp]
\centering
\caption{\textbf{Main spatial-learning and route-execution outcomes}}
\label{tab:4}
\footnotesize
\setlength{\tabcolsep}{4pt}
\renewcommand{\arraystretch}{1.25}

\begin{tabularx}{\linewidth}{
    >{\raggedright\arraybackslash}p{0.14\linewidth}
    *{4}{>{\centering\arraybackslash}X}
}
\toprule
\textbf{Condition}
& \textbf{Spatial-structure understanding (\%) $\uparrow$}
& \textbf{Turn-order recall (\%) $\uparrow$}
& \textbf{Route completion (\%) $\uparrow$}
& \textbf{Instruction memorability (1--5) $\uparrow$} \\
\midrule
Baseline
& $81.25 \pm 20.30$
& $87.50 \pm 13.53$
& 70.8
& $3.08 \pm 0.79$ \\

Proposed
& $91.67 \pm 7.95$
& $97.92 \pm 5.18$
& 83.3
& $3.63 \pm 0.86$ \\
\midrule
$p$ value
& 0.160
& 0.031
& 0.375
& 0.043 \\
\bottomrule
\end{tabularx}

\par\smallskip
\begin{minipage}{\linewidth}
\footnotesize
\textit{Note.}
Values are mean $\pm$ standard deviation, except completion rates.
$\uparrow$ indicates that higher values are better.
Cognitive and subjective scores are based on 12 participant-level paired averages;
completion is based on 24 participant--route pairs.
Tests are two-sided and unadjusted for multiple comparisons.
Spatial-structure understanding is assessed using different item sets across
conditions (Appendix A.3).
\end{minipage}
\end{table}

Turn-order recall increased from 87.50\% with baseline instructions to 97.92\% with the proposed instructions, a mean difference of 10.42 percentage points (\(p=0.031\)). Perceived instruction memorability increased from 3.08 to 3.63 (\(p=0.043\)). Both differences reached nominal significance without correction for multiple comparisons, providing preliminary evidence that associating stable cues with geometric actions can support route organization and recall.

Spatial-structure understanding increased from 81.25\% to 91.67\%, but the difference was not statistically significant (\(p=0.160\)). Under the proposed condition, landmark recall was \(81.25\pm23.73\) on a 0--100 scale, indicating that participants could recall landmark-based references from audio. The spatial-structure scores use different item sets across conditions, as specified in Appendix A.3, and should therefore be interpreted cautiously.

Route completion was 83.3\% under the proposed condition versus 70.8\% under the baseline condition, a difference of 12.5 percentage points that was not statistically significant (\(p=0.375\)). On five-point scales, confidence increased from 2.58 to 3.13, while cognitive load decreased from 3.13 to 2.92; neither difference was significant. Instruction clarity and route familiarity were similar across conditions. The observed advantages therefore primarily concern turn-order recall and perceived memorability.

The study provides initial behavioral evidence that structured auditory descriptions can support route learning without vision. However, participants were blindfolded sighted adults, so these results do not establish effectiveness for visually impaired students. Larger studies with impaired students are needed to evaluate independent navigation and spatial-knowledge transfer.

Together, the experiments demonstrate a workflow from mobile video to reconstructed space and from geometric and visual information to auditory learning materials. Reconstruction and rendering provide spatial observations, consistency checks constrain their conversion into instructions, and the user study offers preliminary evidence for nonvisual route learning.

\section{Conclusions}\label{conclusions}

We presented a rapid-reconstruction framework to support pre-visit spatial learning in unfamiliar educational environments. Starting from a monocular mobile-device video, overlapping-chunk reconstruction and global alignment produce a dense colored point cloud. Geometric refinement, traversability extraction, and route planning define navigable space. Generative rendering supplies panoramas at route keypoints, and geometry-constrained spatial cue extraction and rule-based composition translate visual information into structured auditory instructions.

For an indoor video lasting approximately 3 min, reconstruction and scene preparation take approximately 10--30 min. Across three indoor layouts, the extracted traversable regions preserve the principal connected areas. Model-based verification of 9,223 atomic units from 600 routes yields error rates of 0.046\%, 0.093\%, and 0.428\% for scene facts, spatial relationships, and navigation actions, respectively; 88.33\% of routes are fully correct under the verification criteria. In the user study, turn-order recall and perceived memorability are higher with the proposed instructions, with both differences reaching nominal significance. The route-completion rate is also higher, though the difference is not statistically significant.

Several limitations remain. Some instructions contain insufficiently supported descriptions or errors in distance and turn expressions. The small study with blindfolded sighted participants also limits conclusions about visually impaired students and spatial-knowledge transfer. Future work will strengthen consistency checks between reconstruction and rendering, and will extend evaluation to real educational settings and visually impaired participants, including longer-term learning and route execution.

\section*{Declarations}\label{declarations}

\textbf{Funding} This work was supported by the Beijing Natural Science Foundation (4262052), the Beijing Science and Technology Plan Project (Z251100006125007), and the National Natural Science Foundation of China (62572059).

\textbf{Declaration of competing interest} The authors declare that they have no conflict of interest.

\textbf{CRediT author statement} \textbf{Shiqi HUANG}: Methodology, Software, Experiment design and implementation, Data curation, Validation, Writing. \textbf{Chenhe FAN}: Writing, Editing, Data curation. \textbf{Zihan Wang}: Conceptualization, Methodology, Writing-Reviewing. \textbf{Bojian LI}: Experiment implementation, Validation. \textbf{Yachun FAN}: Investigation, Conceptualization, Methodology, Experiment design, Writing, Funding acquisition. \textbf{Jianwei GUO}:Investigation, Funding acquisition, Writing-Reviewing.

\textbf{Ethics approval and informed consent} Written informed consent was obtained from all participants
before participation in the study.

\textbf{Data availability} The data used in this study are publicly available at\newline\url{https://github.com/shiqi1717123/video-to-spatial-learning}.

\clearpage
\appendix
\renewcommand{\thesubsection}{A.\arabic{subsection}}
\renewcommand{\theHtable}{A.\arabic{table}}
\renewcommand{\thetable}{A.\arabic{table}}
\setcounter{table}{0}
\section{Supplementary user-study materials}\label{appendix-a-supplementary-user-study-materials}

\subsection{Study design and procedure}\label{study-design-and-procedure}

The study used a within-participant design with two conditions and 12 sighted adults aged 18--23 (five men and seven women), who completed route learning and physical route execution while blindfolded. Six physical routes in SceneA were used for formal testing, with one additional practice route excluded from analysis. Each participant completed two physical routes under both conditions, yielding four formal rounds per participant, 48 task records overall, and 24 per condition.

Both conditions used the same planned routes and geometric action sequences, but differed in wording and information content. Baseline instructions expressed distances in meters and specified turn directions and angles. The proposed instructions converted distances to step counts, added body-orientation and post-turn step-count-reset cues, and incorporated stable landmarks and spatial relationships. The comparison therefore concerns the complete instruction schemes; differences cannot be attributed solely to adding landmarks. Voice, speech rate, and volume were identical across conditions. Each complete route recording was played twice, followed by recall questions. Navigation audio was disabled during execution, while an experimenter followed and intervened if necessary for safety. Encounters with the same physical route were separated and articipants were not told that the route was repeated.

Audio was synthesized using Microsoft Huihui Desktop, with the rate set to 0, the volume set to 100, and an inter-sentence pause of 700 ms. The proposed condition converted distances using a fixed value of 0.54 m per step for all routes.

\begin{figure}[H]
\centering
\includegraphics[width=0.6\linewidth]{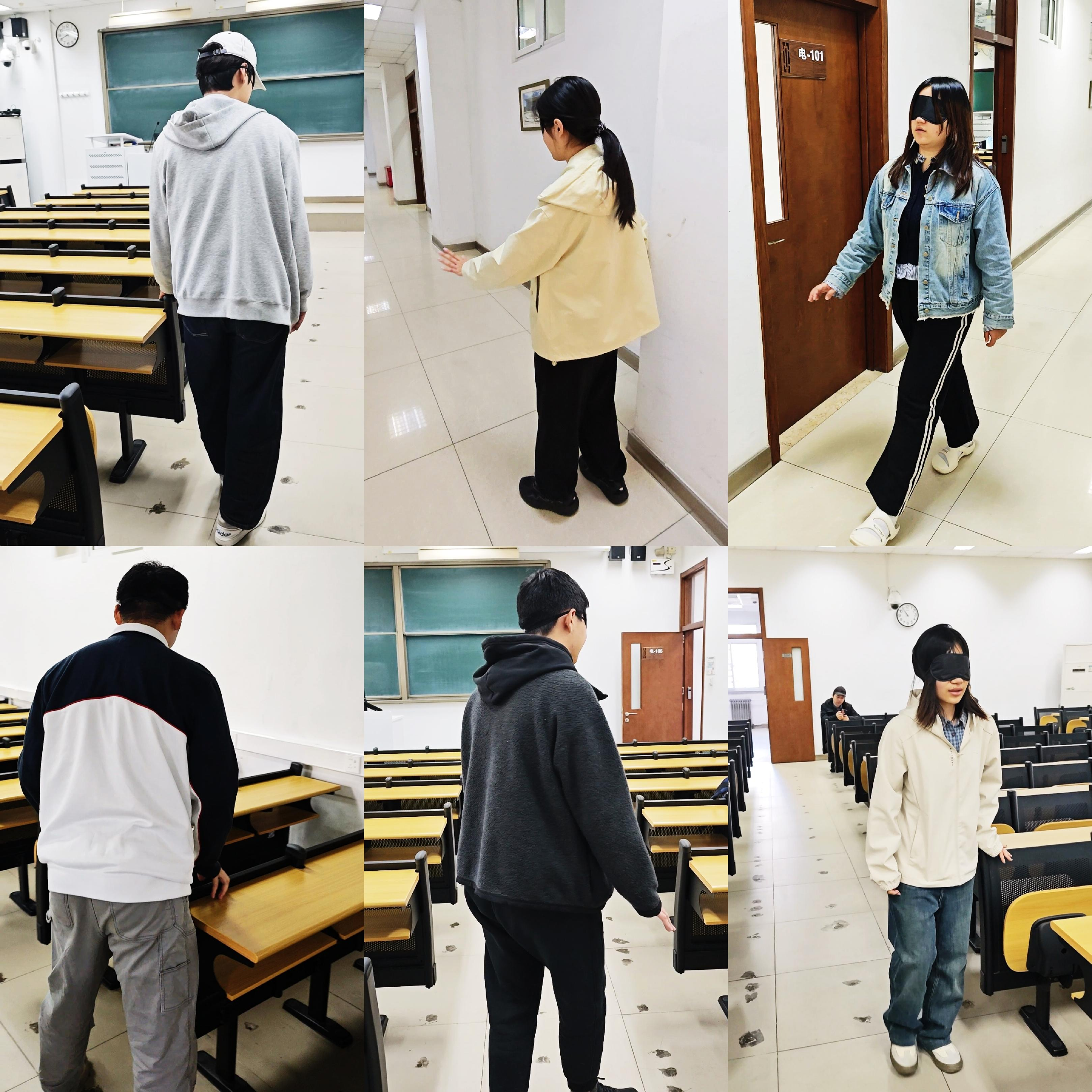}
\caption{\textbf{Experimental setup and procedure of the preliminary user study.} Participants completed auditory route learning and blindfolded route execution under experimenter supervision.}
\label{fig:study-setup}
\end{figure}

\subsection{Route and condition order}\label{route-and-condition-order}

Route codes A, B, C, D, E, and F correspond to \texttt{route\_109}, \texttt{route\_169}, \texttt{route\_87}, \texttt{route\_48}, \texttt{route\_194}, and \texttt{route\_183}, respectively. These codes are distinct from the scene identifiers; all six routes are in SceneA. In Table A.1, the suffix following each route code denotes the condition: B for baseline and P for proposed.

\begin{table}[H]
\centering
\caption{Formal task order for each participant}
\label{tab:A.1}
\footnotesize
\setlength{\tabcolsep}{4pt}
\renewcommand{\arraystretch}{1.15}
\begin{tabularx}{\linewidth}{*{5}{>{\centering\arraybackslash}X}}
\toprule
\textbf{Participant} & \textbf{Round 1} & \textbf{Round 2} & \textbf{Round 3} & \textbf{Round 4} \\
\midrule
P01 & A-B & B-P & A-P & B-B \\
P02 & B-P & A-B & B-B & A-P \\
P03 & B-B & E-P & B-P & E-B \\
P04 & E-P & B-B & E-B & B-P \\
P05 & E-B & A-P & E-P & A-B \\
P06 & A-P & E-B & A-B & E-P \\
P07 & C-B & D-P & C-P & D-B \\
P08 & D-P & C-B & D-B & C-P \\
P09 & D-B & F-P & D-P & F-B \\
P10 & F-P & D-B & F-B & D-P \\
P11 & F-B & C-P & F-P & C-B \\
P12 & C-P & F-B & C-B & F-P \\
\bottomrule
\end{tabularx}
\par\smallskip\begin{minipage}{\linewidth}\footnotesize\textit{Note.} B: baseline; P: proposed. Each entry combines a physical-route code and an instruction condition.\end{minipage}
\end{table}

Six participants started with baseline and six with the proposed condition. Each round contained six observations per condition. Each condition included 12 first and 12 repeated exposures. For each physical route, there were two records for each of the four condition-by-exposure combinations.

\subsection{Scoring and units of analysis}\label{scoring-and-units-of-analysis}

\begin{table}[H]
\centering
\caption{Route-learning questions and scoring}
\label{tab:A.2}
\footnotesize
\setlength{\tabcolsep}{4pt}
\renewcommand{\arraystretch}{1.15}
\begin{tabularx}{\linewidth}{>{\centering\arraybackslash}p{0.08\linewidth} >{\raggedright\arraybackslash}p{0.38\linewidth} >{\raggedright\arraybackslash}X}
\toprule
\textbf{Item} & \textbf{Content} & \textbf{Scoring} \\
\midrule
Q1 & Number of turns & 0, 1, or 2 \\
Q2 & Turn directions and order & 0, 1, or 2 \\
Q3 & Key landmarks & Proposed: 0, 1, or 2; baseline: not applicable \\
Q4 & Landmark order & Proposed: 0, 1, or 2; baseline: not applicable \\
Q5 & Relative order of turns and landmarks & Proposed: 0, 1, or 2; baseline: not applicable \\
Q6 & Retelling the complete route & 0, 1, or 2 \\
Q7 & Route familiarity & Self-rating from 1 to 5 \\
\bottomrule
\end{tabularx}
\end{table}

For Q1--Q6, a score of 2 indicates a completely correct answer, 1 indicates that at least half of the key content is correct with a largely valid order, and 0 indicates an incorrect answer, less than half correct, or no response. Because baseline instructions contain no landmarks, Q3--Q5 and landmark recall are not scored under the baseline condition; nonapplicable values are not replaced with zero. Q7 asks, ``How familiar would you feel with this route if you had to walk it independently now?'' Responses range from 1 (completely unfamiliar) through 2 (rather unfamiliar), 3 (moderately familiar), and 4 (rather familiar) to 5 (very familiar).

Spatial-structure understanding is calculated as \(\operatorname{mean}(Q2,Q5,Q6)/2\times100\) for the proposed condition and \(\operatorname{mean}(Q2,Q6)/2\times100\) for baseline. Turn-order recall is \(\operatorname{mean}(Q1,Q2,Q6)/2\times100\) in both conditions. Landmark recall is defined only for the proposed condition as \(\operatorname{mean}(Q3,Q4,Q5)/2\times100\). All three scores range from 0 to 100. Spatial-structure understanding uses different item sets across conditions, and no between-condition test is performed for landmark recall. Route familiarity is the Q7 score.

Route completion is recorded during execution, and the completion rate is the number of successful tasks divided by the number of tasks in that condition. After execution, participants rate instruction clarity, memorability, confidence in completing the route, and cognitive load on five-point scales. A score of 1 indicates a very low rating or strong disagreement, and 5 indicates a very high rating or strong agreement; higher cognitive-load scores indicate greater effort.

The main continuous and ordinal comparisons use participants as the unit of analysis. Each participant's two route scores are averaged within each condition, and the resulting 12 paired values are compared using exact Wilcoxon signed-rank tests. Completion outcomes are paired by participant and physical route, giving 24 pairs for an exact McNemar test. All tests are two-sided with a significance threshold of 0.05. The reported landmark-recall value of \(81.25\pm23.73\) is descriptive across the 24 tasks under the proposed condition; other main cognitive and subjective scores use participant-level aggregates.

\subsection{First and repeated exposure}\label{first-and-repeated-exposure}

Within each participant-by-route combination, the earlier round is defined as the first exposure and the later round as the repeated exposure. Each participant contributes one first and one repeated observation per condition. Table A.3 reports means and within-condition paired tests; Table A.4 compares the changes between conditions. Continuous and ordinal outcomes use exact Wilcoxon signed-rank tests, and completion outcomes use exact McNemar tests.

\begin{table}[!htbp]
\centering
\caption{Within-condition comparisons of first and repeated exposure}
\label{tab:A.3}
\footnotesize
\setlength{\tabcolsep}{4pt}
\renewcommand{\arraystretch}{1.15}
\begin{tabularx}{\linewidth}{>{\raggedright\arraybackslash}p{0.27\linewidth} *{4}{>{\centering\arraybackslash}X}}
\toprule
\textbf{Measure} & \textbf{Baseline first / repeat} & \textbf{p value} & \textbf{Proposed first / repeat} & \textbf{p value} \\
\midrule
Spatial-structure understanding & 75.00 / 87.50 & 0.250 & 87.50 / 95.83 & 0.109 \\
Route familiarity & 3.17 / 3.25 & 1.000 & 3.25 / 3.25 & 1.000 \\
Turn-order recall & 83.33 / 91.67 & 0.250 & 95.83 / 100.00 & 0.500 \\
Instruction clarity & 3.83 / 4.17 & 0.656 & 4.00 / 4.08 & 1.000 \\
Instruction memorability & 2.75 / 3.42 & 0.266 & 3.67 / 3.58 & 1.000 \\
Route-completion confidence & 2.17 / 3.00 & 0.068 & 3.17 / 3.08 & 0.094 \\
Cognitive load & 3.08 / 3.17 & 1.000 & 2.92 / 2.92 & 1.000 \\
Route completion & 83.33 / 58.33 & 0.250 & 75.00 / 91.67 & 0.500 \\
\bottomrule
\end{tabularx}
\par\smallskip\begin{minipage}{\linewidth}\footnotesize\textit{Note.} Spatial-structure understanding, turn-order recall, and route completion are percentages; other measures use five-point scales. Each test uses 12 pairs. No within-condition difference between first and repeated exposure reaches statistical significance (minimum p = 0.068).\end{minipage}
\end{table}

\begin{table}[!htbp]
\centering
\caption{Between-condition comparisons of exposure-related changes}
\label{tab:A.4}
\footnotesize
\setlength{\tabcolsep}{4pt}
\renewcommand{\arraystretch}{1.15}
\begin{tabularx}{\linewidth}{>{\raggedright\arraybackslash}p{0.40\linewidth} >{\raggedright\arraybackslash}X >{\raggedright\arraybackslash}X}
\toprule
\textbf{Measure} & \textbf{Difference in change} & \textbf{p value} \\
\midrule
Spatial-structure understanding & $-$4.17 & 0.764 \\
Route familiarity & $-$0.08 & 0.750 \\
Turn-order recall & $-$4.17 & 0.688 \\
Instruction clarity & $-$0.25 & 0.844 \\
Instruction memorability & $-$0.75 & 0.184 \\
Route-completion confidence & $-$0.92 & 0.094 \\
Cognitive load & $-$0.08 & 1.000 \\
\bottomrule
\end{tabularx}
\par\smallskip\begin{minipage}{\linewidth}\footnotesize\textit{Note.} The difference in change is proposed (repeat $-$ first) minus baseline (repeat $-$ first). Cognitive-score differences are in percentage points; subjective-score differences use scale points. Paired comparisons use the changes for 12 participants. None of these comparisons is statistically significant (minimum p = 0.094). Failure to detect an exposure effect does not demonstrate the absence of learning effects.\end{minipage}
\end{table}

\end{document}